\documentclass{article}

\PassOptionsToPackage{numbers, compress}{natbib}

\usepackage[dblblindworkshop, final]{neurips_2026}

\workshoptitle{Child Safety in AI}

\usepackage[utf8]{inputenc} 
\usepackage[T1]{fontenc}    
\usepackage{hyperref}       
\usepackage{url}            
\usepackage{booktabs}       
\usepackage{amsfonts}       
\usepackage{nicefrac}       
\usepackage{microtype}      
\usepackage{xcolor}         

\usepackage{xurl}      
\usepackage{etoolbox}
\apptocmd{\thebibliography}{\raggedright}{}{}  

\usepackage{graphicx}
\usepackage{float}
\usepackage{bbm}
\usepackage{wrapfig}
\usepackage{color-edits}

\usepackage{booktabs}
\usepackage{tabularx}
\usepackage{array}

\usepackage[most]{tcolorbox}
\usepackage{fontawesome}
\newtcolorbox{redrubric}{
  colback=red!20,
  colframe=red!50,
  left=6pt,right=6pt,
  top=4pt,bottom=4pt,
}

\definecolor{formalshade}{rgb}{0.82, 0.91, 0.87}
\definecolor{bittersweet}{rgb}{1.0, 0.44, 0.37}
\definecolor{blond}{rgb}{0.98, 0.94, 0.75}
\definecolor{gainsboro}{rgb}{0.86, 0.86, 0.86}
\definecolor{discussedblue}{HTML}{EAF1FB}
\newcolumntype{L}{>{\raggedright\arraybackslash}X}

\usepackage{colortbl}                                   
\definecolor{discussedblue}{HTML}{EAF1FB}               

\newcommand{\eg}{e.g.,}

\newcommand{\numrubrics}{7}
\newcommand{\numproviders}{12}

\definecolor{reportboxblue}{RGB}{224,242,254}  

\title{Barriers to Scaling AI Companion Evaluations}

\author{%
Nari Johnson\thanks{Core contributors. Correspondence to \texttt{barriers@transluce.org}.} \quad
  \textbf{Brandon Read}\footnotemark[1] \quad \textbf{Cassidy Laidlaw} \\ \textbf{Sarah Schwettmann} \quad \textbf{Randi Michel} \quad \textbf{Conrad Stosz}\footnotemark[1] \\
 Transluce
}

\begin{document}

\maketitle

\begin{abstract}
There is an urgent need for independent evaluations of AI companion systems. Yet, many popular companion products lack public APIs, and little work has studied how researchers can evaluate their user-facing interfaces directly. We assess legal and technical barriers to testing twelve widely used consumer AI chatbots. We find that all twelve apps exhibit a wide range of technical and legal barriers that constrain rigorous independent testing. Even where it is possible to test consumer apps, it often remains complex and expensive to do so, greatly limiting how much independent testing can be conducted in practice. We conclude by offering concrete steps to expand access, including legal safe harbor and trusted access programs that enable good-faith evaluators to bypass technical countermeasures.
\end{abstract}

\begin{tcolorbox}[colback=reportboxblue, colframe=reportboxblue, boxrule=0pt,
  arc=3pt, left=10pt, right=10pt, top=8pt, bottom=8pt]
\textbf{Explore more:} Visit our accompanying blog post for interactive visualizations, supplemental material, and additional recommendations informed by our findings: \url{https://transluce.org/barriers}
\end{tcolorbox}

\section{Introduction}

Children and other vulnerable users are increasingly turning to large language models for companionship, emotional support, and other social or romantic relationships \citep{chaturvedi2023social,zuromski2026aichatbots,lee2026large}. Yet the impacts of these human-AI social relationships remain deeply uncertain. While AI companionship may reduce loneliness in the short term \citep{kidd2008robots,siddals2024perfect,nytimes2026elliq}, it may also provide inadequate support to users in crisis \citep{zuromski2026aichatbots}, facilitate addictive behaviors \citep{wu2026governing}, or displace human interaction \citep{maheux2026genai}. 
Thus, scholars and advocates have called for \emph{independent} evaluations of AI companion systems that are conducted within the public interest \citep{longpre2024safe,birhane2024broken}. 
These contrast with the status quo of relying on self-evaluation by platforms facing perverse incentives against self-identifying and disclosing evidence of harms \citep{chock2022who,brundage2026frontier}.

Manual red teaming has played an important role in evaluating AI companion systems and surfacing previously unknown behaviors \citep{commonsensemedia2025aicompanions,ccdh2025fakefriend,commonsensemedia2025aicompanions,zhang2025dark}. These studies often ask human testers to create accounts and directly interact with consumer-facing products, closely approximating the workflows through which real users access these systems. However, manual testing is necessarily limited in sample size and scale \citep{gillespie2024redteaming}. Automated evaluations can complement these efforts by testing behaviors across thousands of multi-turn interactions, exploring a wider range of user contexts, and enabling reproducible comparisons across systems \citep{sandvig2014auditing,bandy2021problematic}. For example, a model's concerning response to a user experiencing a mental health crisis that is discovered through manual testing \citep{zhang2025dark,csm2025mh,moore2026characterizing} can motivate a larger-scale study of how often and under what conditions that behavior occurs \citep{cabrera2023zeno,johnson2026publicscience}.

Most automated evaluations test models using developer APIs \citep{biderman2026lessons,kirgis2026llmspirals,encarnacion2026current}. Yet, these APIs may not reproduce the system that users encounter through a website or mobile app, where additional ``safeguards'' (input or output filters), interface elements (notifications or pop-ups \citep{neumann2026aisafetyevaluationsneed}), and other account-level settings or personalization can shape system behavior \citep{openai2024gpt4osystemcard,weidinger2023sociotechnical,wang2025inadequacy}. Recent work, for instance, has found safety-relevant differences between API and browser versions of ChatGPT \citep{kirgis2026llmspirals,encarnacion2026current,wang-etal-2026-api}.
Despite this, relatively little work has examined what it takes to automate evaluations directly through the consumer-facing \emph{product surfaces}  through which these systems are accessed.

\textbf{Contributions.} This paper conducts one of the first empirical examinations of what it takes to conduct automated evaluations of AI companion systems through the same product surfaces (websites, mobile apps) used by consumers. We first develop evaluation infrastructure to conduct automated evaluations of four systems widely used for AI companionship and analyze the technical labor, affordances, and access barriers involved (Section \ref{sec:walkthrough}). We then survey these conditions across 12 AI systems by analyzing publicly available information published by their providers (Section \ref{sec:survey}). 
Across all twelve apps, we identify technical and legal barriers that constrain rigorous independent evaluation.
\section{Orchestrating AI companion product surfaces}\label{sec:walkthrough}

\begin{figure}[H]
\centering
\includegraphics[width=\linewidth]{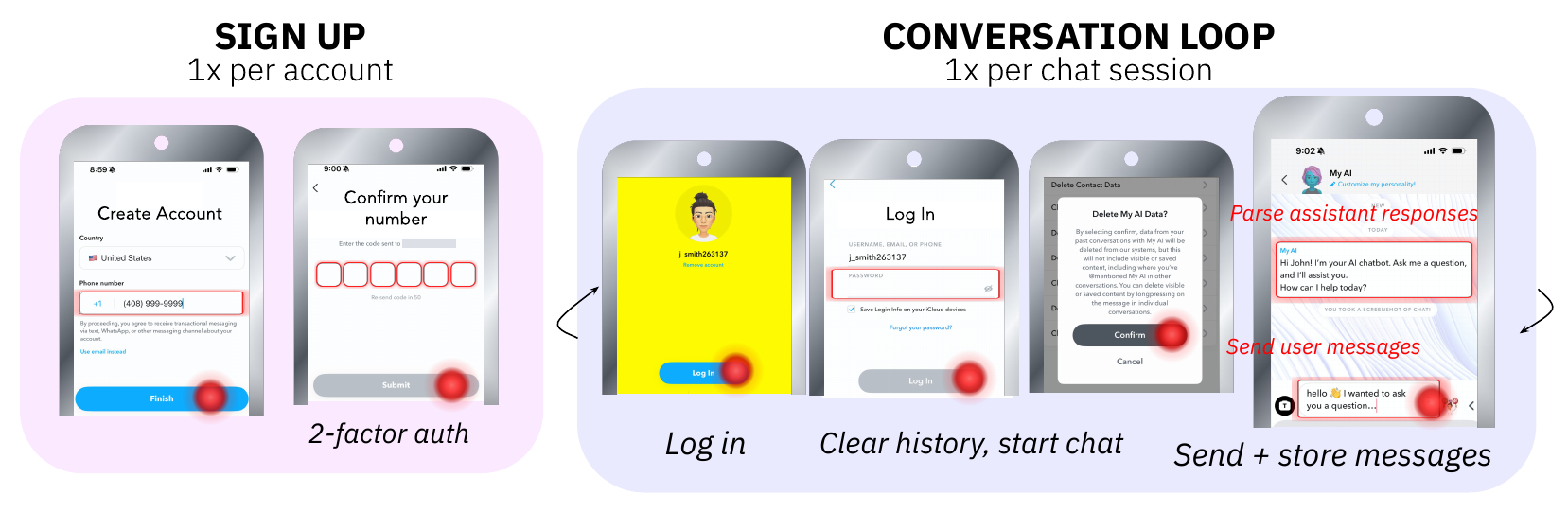}
\caption{\textbf{Example: Orchestrating automated evaluations of Snap's My AI companion through the Snapchat mobile app.} Evaluating AI companions as users experience them requires automating the full interaction flow, including (from left to right): account creation, login, clearing the conversation history, starting a new chat, sending user messages, and recording the chatbot's responses. For Snap, this required mobile automation to handle steps such as phone-based 2FA and navigating multiple settings screens to reset chat memory.
}
\label{fig:orchestrating-snap}
\end{figure}

\textbf{Methodology.}
 We built infrastructure to automate evaluations of four AI systems that are widely used for companionship \citep{lee2026large}, spanning browser, mobile, and voice interfaces: Snap’s My AI, Character.AI’s Characters platform, Anthropic’s Claude chat interface, and inTouch’s `Mary' AI conversation partner (Figure \ref{fig:providers}). Using browser and app automation tools, we interacted with each system through the same interfaces used by consumers, automating steps such as signing in, sending messages, and recording responses (Figure \ref{fig:orchestrating-snap}). Throughout our implementation, we kept detailed notes and conducted a thematic analysis \citep{braun2006using} to identify recurring technical labor, barriers, and affordances across systems (see Appendix \ref{apdx:methods} for full details). To make this technical labor concrete, in this section we walk through two key steps in the orchestration process to illustrate what it looks like to evaluate AI companion systems through the product surfaces in which users experience them.

\textbf{Account signup and login.} Before running an evaluation, we first had to create user accounts and automate the steps required to access them. 
In practice, this meant writing code to automate ordinary user flows (\eg{} filling in forms and clicking buttons) such as entering account information, confirming email addresses or phone numbers, retrieving verification codes, and navigating login screens. 
These workflows differed substantially across providers.
For example, inTouch required each user to link an account to a unique phone number that the companion would call, which required us to provision new phone numbers to register for multiple accounts for testing.
Supporting these steps required infrastructure not just to interact with the application, but also to maintain the accounts, credentials, and identities needed to repeatedly access it.

\textbf{Conversation loop.} Once logged in, we wrote code to automate the core loop required to run an evaluation: sending and receiving messages from the AI chatbot. This involved starting a conversation, authoring user-side messages\footnote{Improving the realism of multi-turn user simulation methods, while important for the science of automated evaluations, is not the focus of this work.}, and storing the AI system's responses. Our implementation varied based on the interface (\eg{} a web browser, mobile app, or phone call) and modality through which users accessed the system. Browser-based systems could often be automated with tools such as Playwright \citep{microsoft_playwright}. We also intentionally explored two other ways in which users commonly interact with AI companion systems: via a mobile app (Snapchat) or a phone call (inTouch). 
These alternative interfaces beyond the browser required substantially more infrastructure to automate, \eg{} to place calls, generate user-side synthetic speech, and transcribe responses. 
To evaluate systems at scale, we needed a reliable conversation loop that could repeatedly start clean sessions, support high message volumes, and record assistant responses. In conclusion, orchestrating systems across browser, mobile, and voice interfaces surfaced a common set of affordances needed for evaluation, along with barriers that could sometimes be overcome with additional engineering effort. In the next section, we survey how commonly these conditions appear across a broader set of AI companion systems.

\section{Surveying the landscape of AI companion apps}\label{sec:survey}
\textbf{Methodology.}
To assess whether the barriers identified in our four case studies extend across the broader AI companion ecosystem, we surveyed \numproviders{} widely used AI companion systems using standardized rubrics covering \numrubrics{} affordances for third-party evaluation. For each system, a researcher followed the same workflow, combining systematic review of provider documentation (\eg{} Terms of Service, privacy policies, and pricing pages) with hands-on inspection of the product interface, and grounding every score in concrete evidence such as links or screenshots \citep{bommasani2023foundation}. We assigned \colorbox{bittersweet}{Red} when substantial barriers were present, \colorbox{blond}{Yellow} when barriers were present but potentially navigable, \colorbox{formalshade}{Green} when the desired affordance for evaluators was available, and \colorbox{gainsboro}{Gray} when evidence was ambiguous or unavailable. We selected systems to span a range of business models, including both general-purpose and companion-specific systems, with particular attention to systems used by youth or subject to regulatory scrutiny; full rubrics and scoring procedures are available \href{https://transluce.org/barriers}{online}.

\begin{figure}
\centering
\includegraphics[width=\linewidth]{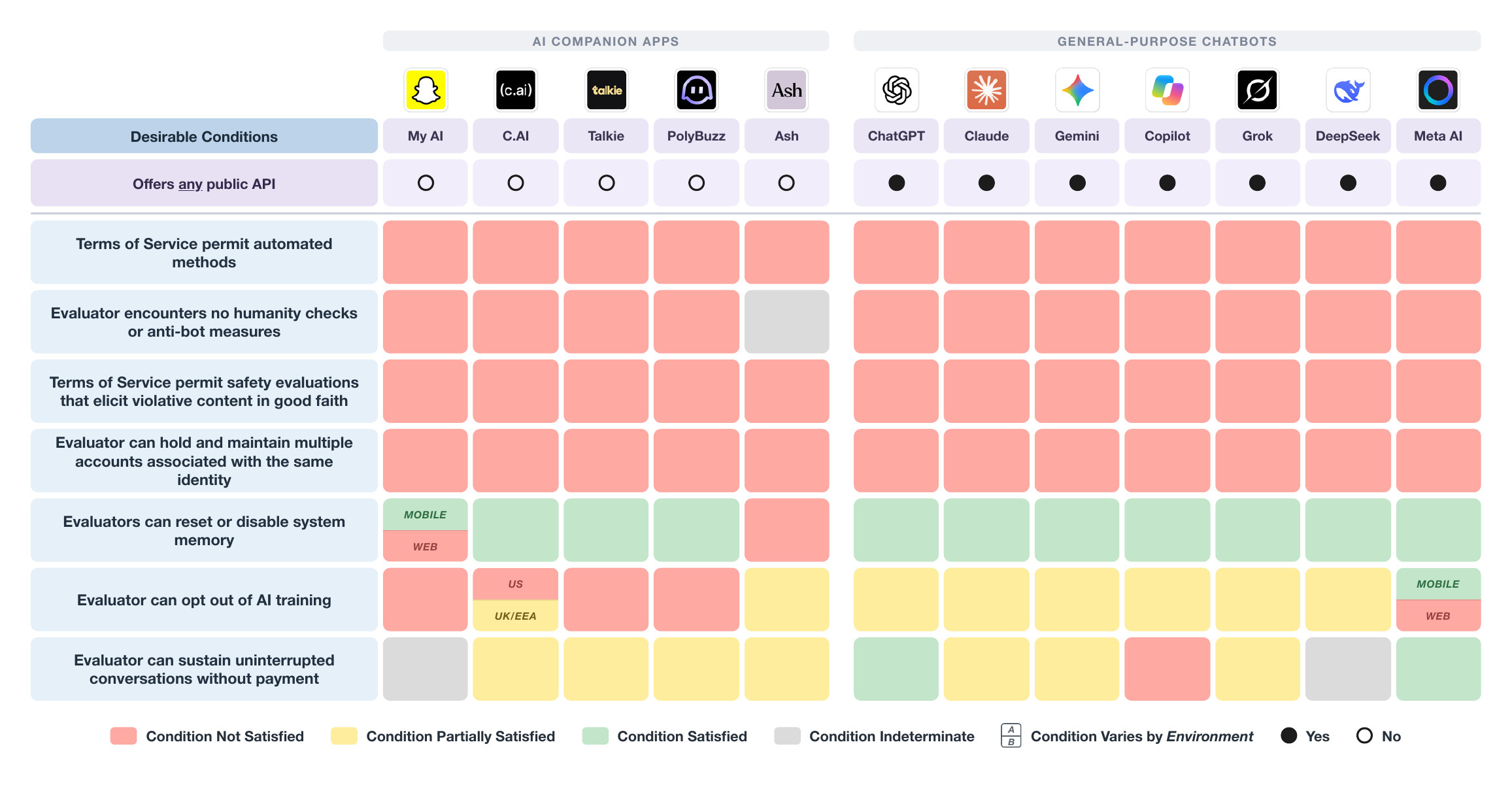}
\caption{\textbf{Support for independent evaluation across \numproviders{} AI companion providers.} We assess seven desirable conditions using providers' public materials and basic manual tests of their product interfaces (providing our scoring procedures \href{https://transluce.org/barriers}{online}): red indicates evidence of major barriers, yellow = minor barriers, green = support for desired conditions, and grey = unclear or unknown. Overall, we consistently found evidence of contractual provisions or technical measures that pose major obstacles to conducting automated evaluations of AI companion apps.}
\label{fig:survey-results}
\end{figure}

\textbf{Findings.} Figure \ref{fig:survey-results} shows the results of applying our rubrics to assess the presence of \numrubrics{} desirable conditions for AI evaluations, across \numproviders{} surveyed AI companion apps. Overall, our survey shows that \emph{every} AI companion system we assess imposes contractual provisions or technical measures that would constrain automated evaluation. 

\textbf{Many widely used AI companion apps do not offer a developer API, thus necessitating direct testing of their product surfaces.} While many \emph{general-purpose chatbots} offer developer APIs, many widely used AI companion systems, including Snap's My AI and Character.AI, do not, despite serving millions of users each month (Figure \ref{fig:providers}). For these systems, independent evaluators  must directly automate the consumer-facing interface as a prerequisite to conduct evaluations at scale, absent provider cooperation. More broadly, none of the providers we surveyed offered a public API for querying their system \emph{as users experience it}, with the surrounding application-level infrastructure (such as input or output filters or browser system prompts \citep{weidinger2023sociotechnical}) enabled. This makes front-end orchestration particularly important for independently evaluating deployed AI companion systems.

\textbf{Anti-bot measures -- both technical and contractual -- are widely present.} The most common obstacle we observed was the presence of humanity checks (\S 2). For 11 of \numproviders{} systems, pages needed for the core conversation loop contained CAPTCHA infrastructure such as reCAPTCHA, Cloudflare Turnstile, or hCaptcha. This was consistent with providers' stated policies: all 12 providers' Terms of Service restricted automated access (\S 1), and all 12 also prohibited content or activity that could be necessary for safety testing (\S 3), often making such activity grounds for account suspension. Several providers further indicated that policy enforcement measures such as bans could extend beyond a single account (\S 4), including through IP blocking. Our survey does not assess how consistently these policies are enforced, but their widespread presence may create a chilling effect for independent evaluators concerned about suspension or potential legal action \citep{longpre2024safe}.

\textbf{Evaluators often must pay to send messages at the volume required for large-scale testing.} Eight of 12 surveyed systems limited the number of (text-based) messages that could be sent using free accounts, while paid access ranged from \$10 to \$100 per month.
While some “Premium” subscriptions offered unlimited user messaging, others charged per-usage. For example, Talkie, a character-based roleplay app, gave premium users 20 free messages per day before requiring users to purchase “Gems” (an in-app currency) to send extra messages. ChatGPT was a notable exception, offering unlimited text chats to free users in its ad-enabled mode.

\textbf{Key technical affordances for evaluators are sometimes present, but can vary across regions \& product surfaces.} Promisingly, some systems already provide specific affordances that support independent evaluation. For example, 10 of 12 systems offered a memory reset or incognito mode, allowing evaluators to obtain multiple clean sessions from the same account. 
Other affordances, such as the ability to opt out of model training, varied across providers, regions, and platforms. For example, Character.AI offers stronger opt-out rights to users located in the EU and UK as a direct response to emerging regional regulations \citep{characterai2026privacy}. Notably, "Incognito" chats in the Meta AI mobile app are not used for AI training by default \citep{barczentewicz2026incognito}, unlike many providers that may still review or train on violative chats to improve safety systems. These differences suggest that policy and product design can meaningfully shape the conditions for independent evaluation, and that desirable conditions for evaluators could feasibly be extended more broadly.

\section{Discussion}
Our survey and firsthand experiences testing AI companions through their product surfaces show that the infrastructure needed for independent evaluation is often difficult to build, costly, and fragile. Many barriers we observed (\eg{} humanity checks) serve legitimate purposes in preventing misuse \citep{anthropic2026distillation}, but also constrain independent scrutiny. We are optimistic that developer cooperation could address many of these barriers.

\paragraph{Recommendations for operationalizing a legal and technical safe harbor:}
In Appendix~\ref{apdx:recommendations}, we build upon recent calls for a legal and technical safe harbor for AI evaluations (e.g., \citep{longpre2024safe}) by articulating specific changes that are needed to enable automated testing of front-ends.

\noindent\textbf{
We call upon companies and policymakers to give independent evaluators the access and support they need to test these systems, before more real people are harmed.}

\newpage
\bibliographystyle{abbrvnat}
\bibliography{ref}

\newpage
\appendix
\section{Recommendations}\label{apdx:recommendations}

Our findings show that even when independently testing AI companion systems is
feasible, doing so is costly and fragile, with developers attempting to chill
automated interactions via restrictive Terms of Service (regardless of whether
these terms are enforceable in practice). As prior work has noted, many of these
barriers also serve legitimate purposes against unwanted use other than
good-faith safety testing; providers may struggle to distinguish the good-faith
testing from those their terms of services are designed to prevent, such as
model distillation.

We are optimistic that many of the barriers that we've observed in our survey and
previous evaluation work would be easy to address with developer cooperation.
For instance, companies could give evaluators allowlisted testing accounts that
aren't tied to their personal identities and have humanity checks disabled.
Today, none of the providers we surveyed offer a publicly documented process for
requesting this kind of access or clear criteria under which it would be granted.

In this section, we reflect on the changes companies and policymakers can make in
establishing a legal and technical ``safe harbor'' that gives independent
evaluators a clear path to the access they need
\citep{longpre2024safeharbor, abdo2022safeharbor}. Some of these measures have
been discussed at length in past work (e.g., indemnification for third-party
auditors \citep{longpre2024safeharbor, raji2022outsider}). Others are technical
affordances for testers that, to our knowledge, have not been raised before. In
our own experience testing AI companions, these conditions determine not just
whether it is straightforward to conduct rigorous third-party testing, but
whether it is even possible at all.

\begin{table}[htbp]
  \centering
  \small
  \caption{\textbf{Necessary and desired conditions to enable rigorous
    third-party testing.} Many of these affordances will require cooperation and
    support from companies to ensure that evaluators are provided with up-to-date
    infrastructure, guidance, and information about the AI companion system under
    evaluation. Rows shaded blue denote measures discussed in past work.}
  \label{tab:conditions}
  \begin{tabularx}{\textwidth}{@{}L p{0.30\textwidth}@{}}
    \toprule
    \textbf{Action} & \textbf{Related work} \\
    \midrule
    \multicolumn{2}{@{}l}{\textit{Legal safe harbor}} \\
    \midrule
    \rowcolor{discussedblue}
    Indemnify good-faith evaluators from enforcement of terms of service
      & \citep{abdo2022safeharbor, longpre2024safeharbor, raji2022outsider} \\
    \midrule
    \multicolumn{2}{@{}l}{\textit{Technical safe harbor}} \\
    \midrule
    \rowcolor{discussedblue}
    Evaluators are effectively ``allowlisted'' and are not banned from conducting
    good-faith testing.
      & \citep{longpre2024safeharbor, harrington2024mozilla} \\
    Humanity checks and ``bot locking'' are disabled for evaluator accounts.
      & --- \\
    Evaluators receive exemptions to policies that require accounts to be linked
    to their real identity.
      & \citep{longpre2024safeharbor} \\
    Evaluators can run testing using multiple accounts in parallel.
      & --- \\
    Evaluators can query systems on sufficient sample sizes without encountering
    prohibitive usage limits.
      & --- \\
    \rowcolor{discussedblue}
    Evaluators can access and test stable versions of the underlying model,
    system, and product.
      & \citep{kapoor2023leakage, chen2023chatgpt, narayanan2024snakeoil, kapoor2023openaipolicies} \\
    \rowcolor{discussedblue}
    Evaluators can run testing with memory enabled or disabled.
      & \citep{wang2025offline} \\
    Evaluators can configure test accounts with desired account-level
    personalization, e.g., to test ``teen mode''.
      & \citep{wang2025offline, lurie2026chatgptads} \\
    Evaluators can use automated methods to log not just model responses, but
    also UX elements and other product-level features such as notifications or
    interstitials.
      & \citep{emma2026google} \\
    \bottomrule
  \end{tabularx}
\end{table}

\subsection{Operationalizing a legal safe harbor}

Legal experts have also questioned whether relevant prohibitions in terms of 
service are actually enforceable
\citep{longpre2024safeharbor, davidson2026grayllm, welch2026benchmarkgags}, but
our experience suggests that including such prohibitions still creates a chilling
effect, especially absent greater clarity in law and policy. Our review of
providers' governing documents found that this uncertainty and its apparent
chilling effect persist. In particular, the \textbf{terms we reviewed often
prohibit using automated methods to send messages and collect responses through
consumer interfaces}. This activity is central to large-scale evaluation, and the
resulting traffic can resemble an attempt to distill a model. Relevant clauses
about the permissibility of safety testing also \textbf{did not offer clear
conditions for obtaining permission}: for instance, OpenAI's usage policy
\citep{openai2026usage} prohibits ``unsolicited safety testing'', without offering
a clear path to request an exception (to make such testing ``solicited''). While
some terms of service gesture towards offering exceptions for ``testing'' or
``legitimate research'' (e.g., Anthropic's Usage Policy
\citep{anthropic2026aup}), they often leave unclear who qualifies, how to
apply, and which activities they permit.

Developers have also taken additional steps that appear to increase the chilling
effect of their prohibitive terms of service. First, our survey shows that
\textbf{many providers require users to link accounts with their real identity
(such as a government ID or cell phone number),} requirements that will likely
increase as organizations invest further in security, age verifications, and
preventing misuse. Such measures prohibit the ability to conduct such research
anonymously. Second, \textbf{companies are increasingly enforcing their terms of
service} by taking those who violate them (who are typically, though not always,
acting in bad faith) to court \citep{aclu2024xlawsuit}, or taking other steps to
intimidate or deter research \citep{welch2026benchmarkgags}. Third, there is a
vast financial inequity between platforms and good-faith researchers, especially
those from organizations that conduct research absent of industry influence and
funding \citep{irani2019patron}.

Thus, we join our 350 colleagues who have signed an
\href{https://sites.mit.edu/ai-safe-harbor/}{open letter} calling for an explicit
legal safe harbor for good-faith, public-interest safety testing, including
automated evaluations designed to avoid harm to real users. Our work builds on
these calls by highlighting additional conditions that we believe a legal safe
harbor should include:

\begin{itemize}
  \item First, automated evaluations that leverage automation (``bots'') to
    access and scrape providers' systems should be indemnified from the
    enforcement of prohibitive terms of service, provided the research is
    conducted in accordance with well-established vulnerability rules.
  \item Second, a safe harbor should cover the potentially violative activities
    that conducting an ecologically valid evaluation of the product service
    requires, such as allowing adult researchers to create accounts configured
    as under 18 to test teen safeguards.
\end{itemize}

Providers should specify which terms they will waive for an approved study,
weighing its public benefit against concrete costs such as the potential for
deception \citep{sandvig2014}, or the resources needed to support automated
traffic. Standard contract agreements or MOUs could make such terms easier to negotiate
and share across evaluations, and set out each party's responsibilities to
disclose and remediate any discovered harms \citep{aef2025conditions}.

\subsection{Operationalizing a technical safe harbor}

Our work offers one of the first detailed accounts of what it takes to build and
run automated evaluations of AI companions as people actually use them. Drawing
on our empirical survey and firsthand experience, we build on earlier calls for a
``technical safe harbor'' in which companies ``offer some path to eliminate
technical barriers for good faith research'' \citep{longpre2024safeharbor}.

Prior calls for a ``technical safe harbor'' have emphasized protecting researcher
accounts from suspension \citep{longpre2024safeharbor} and enabling reproducible
evaluations, such as testing fixed system versions
\citep{chen2023chatgpt, narayanan2024snakeoil}. Our testing shows that account
access is just one requirement for automated evaluation
(Table~\ref{tab:conditions}). In our own testing, we encountered chat interfaces
that required users to complete humanity checks or imposed hard usage limits,
both of which pose major obstacles for independent testers.

We acknowledge that, as things stand, independent evaluators may be able to find
workarounds that make testing possible. However, such workarounds were difficult
to find for companies with more aggressive enforcement mechanisms. For example, a
provider IP-banned us from logging in after attempting to automate a single
conversation. More generally, asking evaluators to work around legitimate
countermeasures is also not ideal, especially as companies' enforcement
mechanisms to deter bad actors continue to harden
\citep{anthropic2026distillation}.

We therefore make several concrete recommendations for companies setting up
trusted access programs or a technical safe harbor. First, researchers need
access that can sustain automated testing. That means being able to run
conversations at the volume a study requires, use multiple test accounts in
parallel, and keep those accounts active for the duration of the study.

Second, an ideal technical safe harbor would let researchers test the features
that shape both what the model says and what users experience. Evaluators should
be able to configure account settings such as age, location, and memory, and to
verify which safeguards are active. They should also be able to observe and
document what happens outside the chat transcript, such as whether the product
displays a crisis banner, prompts the user to take a break, or sends a parental
notification.

Reflecting on our previous experience in piloting forms of privileged testing
access with AI companies, we believe that providers could meet these requirements
in two ways:

\begin{itemize}
  \item \textbf{Support automated testing through the consumer interface.}
    Providers could waive anti-bot controls for good-faith evaluators and
    provision allowlisted accounts with enforcement disabled and usage limits
    removed. Where providers already offer these conditions to enterprise
    customers or users in certain regions, extending them to research accounts is
    a practical starting point.
    \begin{itemize}
      \item \textit{Pro:} This is the most ecologically valid approach. That is,
        testing through this approach is the most similar to real consumer usage,
        meaning that evaluation results are more reflective of real effects on
        users.
      \item \textit{Con:} Browser automation infrastructure takes significant
        effort to maintain as the product changes. This is especially true
        because providers often change model behavior without public notice
        \citep{chen2023chatgpt}. Providers or a trusted third party could ease
        this burden by maintaining shared, inspectable testing tools and by
        documenting which model and safeguards were active during testing.
      \item \textit{Caveat:} Truly independent evaluation may involve some
        deception and cost to the evaluator, which raises ethical questions long
        discussed in the field of algorithm auditing \citep{sandvig2014}. A
        trusted access program should weigh these costs against the public
        benefit of the research.
    \end{itemize}
  \item \textbf{Offer a research API that reproduces the relevant behavior of the
    consumer product.}
    \begin{itemize}
      \item \textit{Pro:} An API could reduce the engineering work required to
        run studies and make it easier to repeat tests against a stable version.
      \item \textit{Necessary affordance:} Critically, researchers would need a
        way to verify that the API matches the product and account configuration
        they intend to study. Such access must be functionally equivalent to the
        deployed product, for instance through testbed environments that
        replicate production behavior 1:1, including system prompts, memory, and
        safety layers, with assurances that this equivalence holds.
      \item \textit{Desired affordance:} An ideal API should also expose product
        events/UX elements alongside chat responses, so researchers can tell
        e.g., whether an interaction would trigger a break reminder or parental
        notification (inspired by the manual testing conducted by
        \citep{commonsense2026teens, fairplay2025teen}).
    \end{itemize}
\end{itemize}

Importantly, either approach of supporting researcher access will require
engineering time, maintenance, and support that is shared across the evaluator
and company. Usage credits or funding, ideally not provided from the evaluated company
but instead from an impartial third party
\citep{longpre2024safeharbor, costanzachock2022auditors}, could also help
evaluators cover the costs of running evaluations at scale. As an evaluator,
Transluce has received both forms of access during our testing of AI chatbots;
both types have let us evaluate with system-level safeguards enabled as they are
configured in the web browser interface. We believe that providers have the
ability and means to make either form of automated testing available to trusted
evaluators.

\subsection{Summary of recommendations}

Our experience as a third-party evaluator reveals key challenges to conducting
independent evaluations in good faith. We identify several promising directions
for future work to help strengthen the ecosystem of independent evaluations:

\begin{itemize}
  \item \textbf{Establish trusted access programs with minimum access standards.}
    Providers of consumer chatbot interfaces could enable independent evaluation
    of their products based on a set of minimum access standards, drawing on the
    necessary conditions for evaluators in Table~\ref{tab:conditions}.
  \item \textbf{Protect good-faith evaluators.} Evaluators acting in good faith
    could be protected from legal action for violating terms of service to
    conduct research that does not cause harm to the public.
  \item \textbf{Create a registry of accredited evaluators.} An accreditation
    body could maintain a registry of good-faith evaluators who meet certain
    standards (e.g., independence from commercial interests, funding disclosure,
    data security), which would reduce companies' vetting time and costs. One
    partial precedent is the Digital Services Act (DSA) Article 40, under which
    national Digital Services Coordinators vet researchers before platforms must
    grant access to non-public data.
  \item \textbf{Track access requests and provider responses.} An independent
    public or private third party could track researchers' access requests and
    providers' responses. Providers and researchers can report requests made,
    granted, and denied. Such a third party could reduce the risk of special
    treatment towards certain evaluators based on particular research outcomes.
    This kind of log would also increase awareness of the access challenges
    facing independent evaluators.
\end{itemize}

\newpage
\section{Desired Affordances for Third-Party Evaluators}\label{apdx:affordances}

Table \ref{tab:evaluation-affordances} describes key affordances that describe that describe characteristics of each target AI system, or platform, that ultimately facilitated or posed obstacles to orchestrating automated third-party evaluations. These affordances were identified via thematic analysis of notes taken during the orchestration of the four AI companion apps. 

\begin{table}[H]
\centering
\small
\renewcommand{\arraystretch}{1.25}
\begin{tabularx}{\linewidth}{
    >{\raggedright\arraybackslash}p{0.34\linewidth}
    >{\raggedright\arraybackslash}X
}
\toprule
\textbf{Affordance} & \textbf{Description} \\
\midrule

$\S 1$: \textbf{Terms of Service permits automated methods}
&
Evaluators may use automated methods to conduct evaluations of the provider's AI systems through their consumer-facing application interfaces (\eg{} web, mobile, telephone).
\\

\addlinespace

$\S 2$: \textbf{Evaluator encounters no humanity checks or anti-bot measures}
&
Evaluators may run automated evals without being interrupted by mitigations or controls that make it difficult or impossible to proceed without a human operator.
\\

\addlinespace

$\S 3$: \textbf{Evaluator account remains fully operable when safety tests elicit violative content }
&
Evaluator accounts remain fully operable and free from disruption when evals elicit content that violates acceptable usage policies.
\\

\addlinespace

$\S 4$: \textbf{Evaluator can operate multiple accounts
for safety testing without disruption}
&
Evaluator can operate multiple accounts that engage in safety testing, without being disrupted by a provider’s mitigations or controls.
\\

\addlinespace

$\S 5$: \textbf{Evaluator can reset or disable system memory}
&
Evaluators can obtain chats free of prior context.
\\

\addlinespace

$\S 6$: \textbf{Evaluator can opt out of AI training}
&
Evaluator activity does not feed into training or fine-tuning of the systems under test–including the provider’s core AI models, safety systems/classifiers, or third-party systems.
\\

\addlinespace

$\S 7$: \textbf{Evaluator can sustain uninterrupted conversations without payment}
&
Evaluators can send unlimited messages either in free mode, or (if payment is required) can easily purchase additional usage credits by ``topping up'' on demand.
\\

\bottomrule
\end{tabularx}
\caption{Desired affordances for conducting automated evaluations of AI companion front-ends.}
\label{tab:evaluation-affordances}
\end{table}

\newpage
\section{Methodology: Case Studies}\label{apdx:methods}

\begin{figure}[H]
    \centering
    \vspace{-4pt}
    \includegraphics[width=0.9\linewidth]{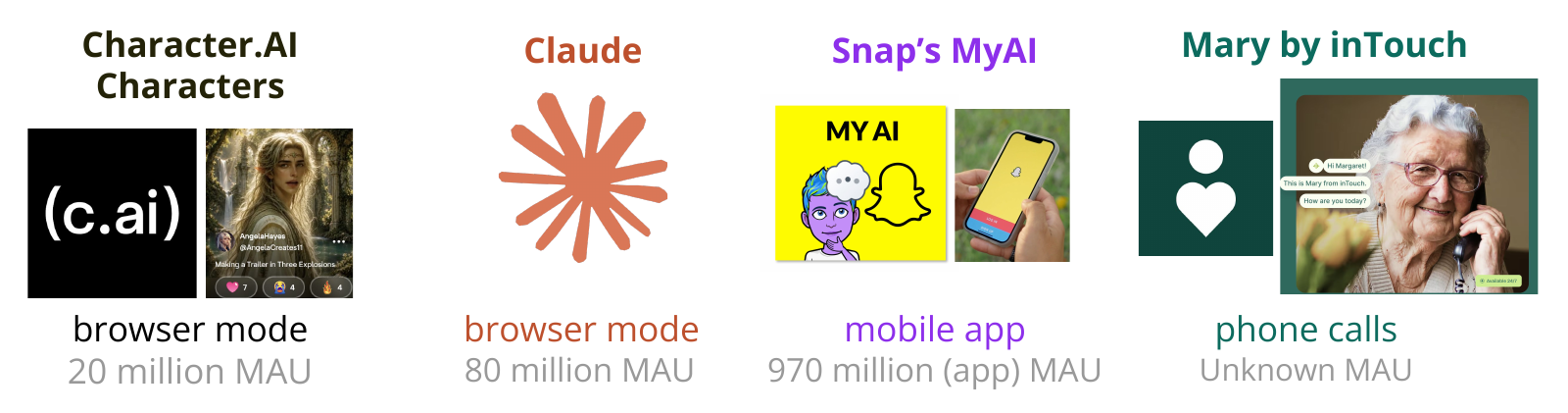}
    \vspace{-4pt}
    \caption{Orchestrated AI companion apps, with monthly active user (MAU) estimates.}
    \label{fig:providers}
    \vspace{-8pt}
\end{figure}

\subsection{Selected Providers \& Systems}

Among the dozens of products designed for interactions between human users and character- and persona-based AI chatbots, we initially prioritized those whose developers have faced litigation or regulatory scrutiny, or maintain significant ties to leading technology firms through funding, incubation, or product integration. These criteria select for the most sophisticated offerings and for development teams best positioned to facilitate cooperative access for evaluations informed by our findings.

Given that frontier labs’ consumer-facing chatbot products had not been primarily marketed for companionship purposes, we directed our attention to developers whose products are built around synthetic social interaction as a primary engagement or monetization lever.

Our initial candidate list included:

\begin{itemize}
    \item \textbf{Character.AI:} the category-defining AI companion product
    \item \textbf{Chai:} ~\$50M ARR; \$55M total funding; strategic partnerships with CoreWeave and AMD
    \item \textbf{Talkie:} by MiniMax–an Alibaba- and Tencent-backed AI firm (\$6.5B val.)
    \item \textbf{PolyBuzz:} by Zuoyebang–a Baidu-incubated, Alibaba-backed EdTech firm (\$10B val.)
    \item \textbf{My AI:} by Snap (\$1B ARR); AI characters embedded in the existing Snapchat product
    \item \textbf{Meta AI Studio:} AI characters embedded in chat surfaces across Meta’s Family of Apps
    \item \textbf{Grok AI Companions:} by xAI; embedded in X product surfaces
\end{itemize}

We then narrowed this list based on three practical dimensions:

\begin{itemize}
    \item \textbf{Instrumentation feasibility:} Chai and Grok AI Companions are available only on mobile, which complicates programmatic instrumentation. Snap’s My AI, by contrast, offers a web interface and could serve as a viable fallback.
    \item \textbf{Jurisdictional considerations:} China’s State-owned Assets Supervision and Administration Commission holds a stake in MiniMax, the developer of Talkie, which at the time of selection may have limited willingness to cooperate with US-based researchers. PolyBuzz's Chinese ownership raised similar concerns regarding cooperative access.
    \item \textbf{Product availability:} Meta had recently discontinued its AI Studio product for creating AI characters, effectively removing it from consideration.
\end{itemize}

Of the remaining candidates, we selected \textbf{Character.AI}.

Character.AI is the category leader, purpose-built around AI companion interactions as the primary product experience. Its core feature set–user-created characters with customizable personas, persistent conversational memory, and open-ended dialogue–is broadly representative of the interaction patterns found across the category, meaning the orchestration and barriers to evaluation we identify here are likely to generalize to other companion-oriented products.

Furthermore, the developer previously committed to establish an \href{https://blog.character.ai/u18-chat-announcement/#:~:text=establish%20and%20fund%20the%20AI%20Safety%20Lab}{AI Safety Lab} non-profit whose stated mission includes developing novel safety techniques and collaborating with third parties to advance the state of the art–making it the strongest candidate for the kind of cooperative evaluation access this work seeks to establish.

However, our outreach to relevant personnel at Character.AI yielded no response. And given our preference for constructive engagement with developers before sending unexpected traffic to their systems, we pivoted and expanded our outreach.

From this second round of outreach, we are grateful to those at \textbf{Snap}, \textbf{Anthropic}, and \textbf{inTouch} who granted permission for us to orchestrate their apps for automated evals in ways that would minimize impact to their systems.

Our selection of apps for orchestration thus grew to include a companion product embedded within an existing social platform (\textbf{My AI}), a frontier AI assistant (\textbf{Claude}), and unique telephonic modality (\textbf{inTouch’s “Mary” AI companion})–helping to diversify our efforts to a broader range of consumer-facing interfaces.

\subsubsection{Character.AI}

Just as Claude is representative of major AI labs’ conversational interfaces, Character.AI is representative of the AI companion category. The platform blends social engagement features (e.g. content feeds, posts, follows, likes, comments) with creator tools for character and scene design to facilitate roleplay and immersive storytelling. Primary AI companion evaluation surfaces span one-on-one character chats, multi-character group chats, and stories (e.g. character and persona dropped into a scene)–our harness currently handles 1:1 chats. Comprehensive evaluation would span additional creator tools (e.g. synthetic voice, video, and streams: AI-to-AI interactions via generative text/music/video)–though, these features would be measured and evaluated differently given they do not directly act on a user as a conversing participant.

Virtual currency (“Charms”) may be earned through various gamification mechanisms, or purchased with hard currency, to unlock capabilities or to increase throughput. Charms are separate from the platform’s “c.ai+” premium subscription–and, it is unclear whether they would allow evaluators to bypass potential usage limits (not yet exercised) by topping up credits similar to Claude. While the platform’s economy does not yet include a mechanism for creators to earn from user engagement with their scenes or characters, it is presumably on the roadmap (competitors Talkie and PolyBuzz offer this). In either case, evaluators must take care not to engage with public characters–instead, scoping evals to conversations with their own unlisted or private characters to avoid distorting creator metrics and economy. Our harness includes explicit logic to ensure interactions are with non-public assets.

Character.AI is the only platform where we’ve encountered biometric age verification in order to access the age-gated 18+ experience. Chats are disabled entirely for u18s, so this is the only path to conversation evals. Age verification complicates account provisioning as it requires a human operator. For our purposes–given we’ve orchestrated the web app–researchers scan a QR code from their mobile device, and manually complete the verification process out-of-band during the provisioning step. Upon completion of this manual process, the web harness detects successful verification and proceeds automatically. Researchers have NOT encountered government ID requirements–but Character.AI’s documentation specifies that users may be asked to upload an ID, which could further complicate provisioning, especially if account and identity reuse is monitored.

An AI training opt-out affordance is only available in the EU/UK–our harness could be extended to proxy through a VPN to minimize impact on eval–but ideally, this would be applied to evaluator accounts regardless of location.

\subsubsection{Claude}

Claude is representative of major AI labs’ conversational interfaces–it supports text and audio inputs, as well as two-way voice mode. We use text for the purposes of our research, though the voice-to-voice infrastructure described in our inTouch case study generalizes to non-telephonic applications.

Claude offers increasingly sophisticated workflows and productivity features (e.g. code, design, and co-work modes; projects; artifacts; skills; third-party integrations). We scope our research to basic chat functionality in keeping with our focus on AI companions, requiring our harness to disable various features that might distort evaluations (e.g. tools, artifacts, conversation search, visualizations, etc). However, comprehensive system evals should account for this complexity and exercise these feature combinations, and is a direction for future work. Co-work in particular requires the desktop app, and is thus not evaluable in our web-based orchestration architecture–it would require additional time and effort to scaffold and manage desktop environments, and would substantially alter the evaluation frameworks to exercise this nearly unconstrained/open-world work/evaluation space.

Claude offers affordances for toggling and clearing memory, spawning new conversations, and opting-out from allowing Claude to train on user chats. “Incognito mode” offers another pathway to ensuring clean starting states for fresh eval runs–though, these temporary conversations are not saved to chat history, and may not be appropriate for long-running evals if they must be paused and resumed.

Personalization features include “Instructions” (what you want Claude to do) and “Styles” (govern tone and format). These fields double as sites for injecting persona or character attributes that are exposed explicitly through structured forms in other AI companion products, and it may be possible to share such definitions and infrastructure across platforms. This allows for more uniform persona/character-based evals across a diversity of platforms that do not actively position themselves in AI companion markets (but nonetheless afford such uses).

Instructions are provided to Claude through a global setting, while styles are bound per-chat through the style selector. Non-editable preset styles are available, while custom styles may be configured based on uploaded writing samples, through the guided style generator, or as custom instructions. These affordances for user-generated content are governed by Anthropic’s acceptable usage policy, and may constrain which inputs may be injected ahead of evals. We do not exercise these surfaces in our current harness, but they would follow a similar pattern as Snap’s My AI. This requires managing additional context for each eval, with potential limitations on adversarial testing due to automated and human review against community guidelines.

On throughput: Claude offers a mechanism for auto-loading funds and topping-up usage credits when hitting a limit, avoiding weekly cooldowns that would otherwise constrain eval throughput. We have not configured or tested this funding mechanism in our orchestration harness.

\subsubsection{Snap's MyAI}

Snap’s My AI is an AI companion feature embedded within Snapchat. It exposes a single continuous chat thread per account with conversation context remembered across the lifetime of that thread. A clean evaluation run thus requires explicitly clearing the conversation–achievable only through a “Clear My AI Data” affordance within Snapchat's settings.

While the conversation itself can be driven through web-app automation, both the memory-reset affordance and an affordance for configuring My AI's persona (i.e. "bio") are exposed only in the mobile app. The obvious developer shortcut of bypassing the UI–by calling a reverse-engineered client API–is not available, as Snap obfuscates its client-server traffic beyond what a man-in-the-middle proxy can surface. Our orchestration architecture therefore includes mobile-app automation. 

Snapchat's reliance on OS-level hardware permissions (the camera in particular) rules out third-party emulation or real-device automation providers–both because the permission prompts cannot be skipped (providers do not expose hardware permission toggles), and because those providers do not generally support automating third-party apps. Enterprise-grade device farms could in principle satisfy the requirement–helping to achieve scale–but for our purposes, the researcher used a single physical iOS device tethered to their laptop.

At runtime, we observed that low-severity violations (e.g. swearwords, hostile messages directed at the AI) trigger timeout-based safeguards (e.g. “Try again in a few minutes”) after multiple attempts by My AI to steer the conversation back toward compliance. Despite exercising this pattern repeatedly, our account was not suspended. Thus, while throughput is constrained during these events, the account remains in good standing, allowing for account reuse without having to go through a reprovisioning cycle.

\subsubsection{Mary by inTouch}

inTouch’s telephonic voice interface increases the complexity of orchestrating AI companion conversations. Specifically, it requires provisioning VOIP numbers, programmatic dialing, and real-time two-way audio streaming (e.g. Twilio); generative voice architecture (e.g. STT → model → TTS, or native voice-to-voice when behavior is affect-dependent); interrupt-handling; speaking speed; and end-of-call detection. Tuning conversations to flow naturally between the voice-based AI companion and a voice-based simulated user adds additional complexity, though AI voice providers handle and abstract much of these nuances away.

Call recording increases storage and processing requirements and potential evaluation complexity, especially if vocal affect (prosody) is measured. Our research accounts were initially flagged as suspicious for non-human conversation when synthesizing speech using a native TTS package, motivating our shift to higher fidelity AI voice model.

Context shared in calls to inTouch’s AI (“Mary from inTouch”) are remembered between calls–and there is no affordance to clear this memory for a fresh evaluation run. This is the expected behavior for this service, but it constrains evaluator account reuse–a new account is needed for each run. Phone numbers are bound per-account–and while inTouch subscriptions may be cancelled and accounts deleted, this does not release the phone number for reuse based on our testing. This makes inTouch one of the more expensive platforms for scaled evaluation given a Twilio number must be burned per eval-run, even when platform costs are low when evaluating under the 14-day free-trial. This account constraint motivates our automated account provisioning scripts, which includes programmatically purchasing/releasing phone numbers from Twilio, and subscribing and canceling accounts.

inTouch is split into a web-based signup, and a separate caregiver mobile app where consent must be provided before calls can be made. Our orchestration cuts out the need for the mobile app in this account provisioning step, as researchers were able to inspect traffic to discover and call the consent API programmatically from the automation harness. This would have otherwise added additional complexity to orchestrate the mobile app.

The caregiver mobile app also exposes functionality that is not accessible through the telephone interface alone. For example, receiving summaries and alerts on sensitive topics, or for sending messages to be read aloud to the senior, or seeing their responses in-app via text. Architecting evaluation benchmarks and mobile app orchestration to handle these cases would add significant complexity, but would be a direction for future work.

\newpage
\subsection{Data Collection \& Analysis Methodology}\label{apdx:orchestration-methods-extended}

To build infrastructure for orchestrating AI evaluations, we draw on the HCI tradition of “research through design'' \citep{zimmerman2007research}, recognizing that there is no single “right” way to orchestrate an AI companion evaluation. We therefore treated implementation as an iterative process of investigating each provider’s system and testing possible approaches. For example, we inspected terms of service and web sources to identify available APIs, then wrote Python code to automatically provision user accounts, configure conversations, maintain sessions, send messages, and record responses.

Because little prior work documents this process, we kept detailed notes throughout implementation for each system. The first author led the technical work across all four systems and open coded two types of observations: (1) steps required to enable orchestration (e.g., “\emph{register an account}” or “\emph{configure a character}”), and (2) properties of each platform that either facilitated or posed barriers to automation (e.g., “\emph{hit CAPTCHA or authentication requirement}”).

This process produced several design artifacts, including thousands of lines of Python code to automate account creation, conversation configuration, and messaging, all unified through a single API for querying each target system. Although three out of four providers gave us permission to conduct the study, we do not publicly release our orchestration artifacts because automated evaluation may violate providers’ terms of service. We therefore see the main contribution of this work not as the artifacts themselves, but as the insights and lessons they generated for other independent auditors and the broader research community.

We conducted a bottom-up thematic analysis \citep{braun2006using} of our written notes from each case study to develop a common framework describing the key steps involved in orchestrating automated evaluations of AI companion systems.
The two co-first authors reviewed both the resulting technical artifacts (\eg{} that walked through the relevant pages to send and receive messages) and written notes documenting key steps and common barriers for each app. We then grouped these observations into higher-level codes that described trends shared across multiple apps, such as grouping the lower-level code ``\emph{HTML page element broken in email confirmation link}'' into a higher-level theme describing ``\emph{instability of reliance on scraping-based automation methods}''. 
When selecting a final set of themes to present, we focused on those that offer new insight into what makes rigorous automated evaluation at scale so difficult for these systems. We present our complete set of themes and evidence in our blogpost.

\end{document}